\pdfoutput=1
\documentclass[journal=jacsat,manuscript=article]{achemso}
\usepackage[T1]{fontenc}
\usepackage{lmodern}
\usepackage{amsmath,graphicx,booktabs,url,placeins}
\setkeys{acs}{super=true}
\SectionNumbersOn
\makeatletter
\renewenvironment{abstract}{\section*{\abstractname}}{\par}
\g@addto@macro\endabstract{\aftergroup\acs@abstract@extras}
\makeatother
\title{Fast Reaction Energetics and Pathway Ranking at Coupled-Cluster Accuracy}
\author{Xinyi Wu}
\affiliation{Department of Computer Sciences, University of Wisconsin--Madison, Madison, WI 53706, USA}
\alsoaffiliation{Department of Chemistry, Hong Kong University of Science and Technology, Kowloon, Hong Kong SAR 999077, China}
\author{Xiao Liu}
\affiliation{Kenneth S. Pitzer Center for Theoretical Chemistry, Department of Chemistry, University of California, Berkeley, Berkeley, CA 94720, USA}
\author{Martin Head-Gordon}
\affiliation{Kenneth S. Pitzer Center for Theoretical Chemistry, Department of Chemistry, University of California, Berkeley, Berkeley, CA 94720, USA}
\author{Lixue Cheng}
\email{lixuecheng@ust.hk}
\affiliation{Department of Chemistry, Hong Kong University of Science and Technology, Kowloon, Hong Kong SAR 999077, China}
\alsoaffiliation{IAS Center for AI for Scientific Discoveries, Hong Kong University of Science and Technology, Kowloon, Hong Kong SAR 999077, China}
\alsoaffiliation{Department of Chemical and Biological Engineering, Hong Kong University of Science and Technology, Kowloon, Hong Kong SAR 999077, China}
\author{Zhilong Song}
\email{zhilong@ust.hk}
\affiliation{Department of Chemistry, Hong Kong University of Science and Technology, Kowloon, Hong Kong SAR 999077, China}
\alsoaffiliation{IAS Center for AI for Scientific Discoveries, Hong Kong University of Science and Technology, Kowloon, Hong Kong SAR 999077, China}

\begin{document}
\setstretch{1.5}
\begin{tocentry}
  \centering\includegraphics[width=3.25in]{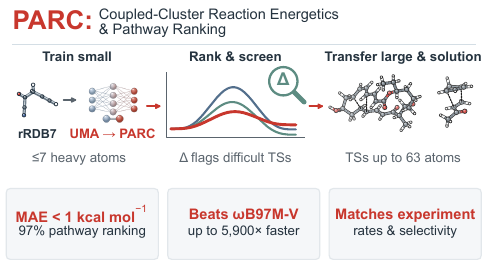}
\end{tocentry}

\clearpage
\begin{abstract}
Predicting kinetics and selectivity across competing reaction pathways demands accurate relative transition-state energies, as small barrier errors can invert pathway ordering and shift rate constants by orders of magnitude. Coupled-cluster theory delivers the required accuracy, yet its steep computational cost prohibits routine evaluation across reaction networks and large organic molecules. Here we present PARC (Pathway Ranking at Coupled-Cluster Accuracy), an interatomic potential fine-tuned from the pretrained UMA model solely on CCSD(T)-F12a total energies of 9,534 small gas-phase reactions from the revisited RDB7 dataset. PARC predicts thermodynamically consistent forward barriers, backward barriers, and reaction energies, achieving mean absolute errors (MAEs) below 1 and 0.3~kcal~mol$^{-1}$ for barriers and reaction energies, respectively. For reactants excluded from training, PARC correctly ranks 97\% of competing pathway pairs separated by 2--5~kcal~mol$^{-1}$. Moreover, the signed barrier difference between pretrained UMA and PARC provides a reference-free diagnostic that identifies transition states with difficult electronic structure from geometries alone. Despite training exclusively on reactions with at most seven heavy atoms, PARC transfers to 224 external barriers with transition states of up to 63 atoms, outperforming $\omega$B97M-V/def2-TZVPD while running up to 5,900 times faster. Paired with published thermal and solvent corrections, PARC reproduces experimental solution-phase activation free energies with an MAE of 1.92~kcal~mol$^{-1}$ (vs 2.97--4.47~kcal~mol$^{-1}$ for four density functionals) and predicts an 81\% Diels--Alder \textit{endo} fraction (vs 51\% for B3LYP), closely matching experiment (79\%). PARC thus breaks the density-functional accuracy ceiling of foundation interatomic potentials, making coupled-cluster-level reaction kinetics and selectivity practical across realistic molecular scales.
\end{abstract}
\clearpage

\section{Introduction}\label{sec:intro}

Predicting which of several competing reaction pathways is favored requires accurate barriers and reliable differences between them. At 298~K, transition-state theory associates a 1.4~kcal~mol$^{-1}$ change in activation free energy with a tenfold rate change at a fixed prefactor.\cite{r1,r56} Small errors in relative transition-state energies can therefore have large consequences for predicted kinetics and product ratios. Because reaction-network models contain many elementary steps whose barriers must be computed,\cite{r3} evaluating competing channels both accurately and rapidly remains a central challenge.

Approximate density functional theory (DFT) often underestimates barriers, particularly when transition states involve stretched bonds and delocalized electron density.\cite{r4,r5,r6} Coupled-cluster theory with single, double, and perturbative triple excitations, CCSD(T), provides a higher-level reference, but its steep computational cost limits the number and size of structures that can be evaluated.\cite{r7,r8} A reassessment of RDB7, referred to here as revisited RDB7 (rRDB7), further assigned electronic-structure diagnostic tiers to flag transition states where single-reference descriptions become unreliable,\cite{r9,r10,r11} complementing wavefunction-based, density-based, and automated multireference diagnostics.\cite{r12,r14,r15,r16,r17} Performing such diagnostic calculations on every elementary step of a large reaction network is, however, similarly prohibitive.

Machine learning has been used to predict individual barriers from molecular graphs and transition-state geometries, or to correct lower-level estimates,\cite{r18,r19,r20,r21,r22,r23,r24,r25,r26,r27} while DFT reaction datasets such as Transition1x and RGD1 have enabled reactive machine-learned potentials.\cite{r28,r29,r30,r31,r32} Pretrained foundation interatomic potentials can now be evaluated rapidly across diverse chemistries and adapted to higher-level energy targets for gas-phase kinetics, transition-state searches, and system-specific studies.\cite{r33,r34,r35,r36,r37,r38,r39,r40,r41,r42,r44} Yet as a recent perspective argued, foundation potentials trained on DFT data inherit a DFT accuracy ceiling, and surpassing DFT in both accuracy and cost requires refining them with accurate \textit{ab initio} energies.\cite{r60} Demonstrating that coupled-cluster fine-tuning truly achieves this goal requires passing three decisive tests. First, because errors of like sign cancel whereas errors of opposite sign reinforce one another, a low average barrier error does not guarantee reliable selectivity; potentials must be tested directly on ranking competing pathways that share a reactant.\cite{r45} Second, because coupled-cluster training energies are practical mainly for small molecules, the accuracy learned from small reactions must transfer to much larger ones, such as those in the BH9 and GMTKN55 benchmarks.\cite{r6,r61} Third, improved gas-phase electronic energies must carry through to solution-phase rate constants and product ratios once thermal and solvent corrections are added, as tested against experimental kinetics and stereoselectivity.\cite{r57,r58}

Here, we introduce PARC by fine-tuning the DFT-pretrained Universal Models for Atoms (UMA) potential solely on CCSD(T)-F12a total energies of reactants, transition states, and product fragments from rRDB7. Because PARC predicts total energies directly, the forward barrier, backward barrier, and reaction energy of every reaction arise from one set of predictions and are thermodynamically consistent by construction. Across both a reaction-level test set and strict reactant-grouped fivefold cross-validation, PARC achieves sub-kcal~mol$^{-1}$ barrier MAEs (0.59--0.73~kcal~mol$^{-1}$) and reaction-energy MAEs of 0.21--0.26~kcal~mol$^{-1}$. For reactants excluded from training, it raises pairwise ranking accuracy for competing pathways separated by 2--5~kcal~mol$^{-1}$ by 10 percentage points over pretrained UMA, reaching 97\%. Crucially, the signed difference between the pretrained UMA and PARC barriers requires no additional calculation or reference energy yet identifies difficult-tier transition states with a ROC AUC of 0.88. Trained exclusively on reactions with at most seven heavy atoms, PARC transfers to 224 external barriers with transition states of up to 63 atoms, where it outperforms $\omega$B97M-V/def2-TZVPD at nearly four orders of magnitude lower cost. Combined with published thermal and solvent corrections, PARC also reproduces experimental solution-phase activation free energies and Diels--Alder \textit{endo}/\textit{exo} selectivity far more closely than four widely used density functionals.

\section{Results and Discussion}\label{sec:results}
\subsection{Ranking Competing Pathways in rRDB7}\label{sec:ranking}
\begin{figure}[!tbp]
\centering
\includegraphics[width=\linewidth]{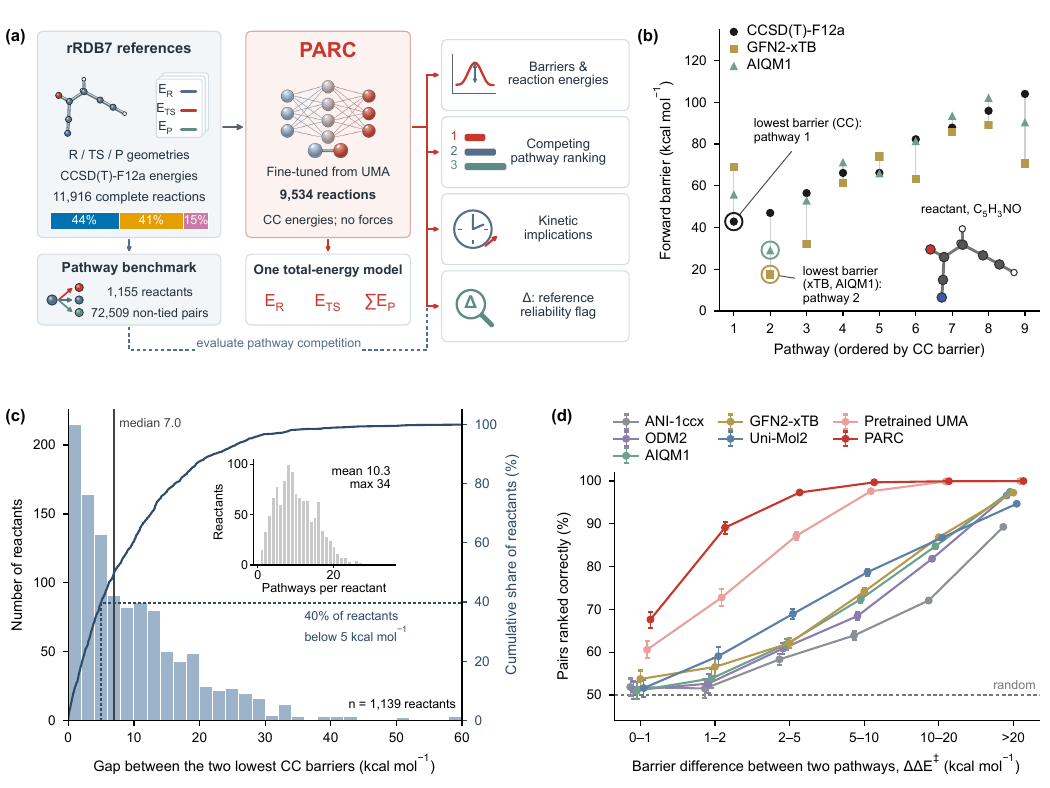}
\caption{Competing electronic-barrier pathways in rRDB7. \textbf{(a)} Reactant geometry grouping and energy-only fine-tuning. Network and energy-profile icons are schematic. \textbf{(b)} Forward barriers for nine pathways of a $\mathrm{C_5H_3NO}$ reactant, ordered by the CCSD(T)-F12a reference. The reference assigns the lowest barrier to pathway 1, whereas GFN2-xTB and AIQM1 both assign it to pathway 2. \textbf{(c)} Gap between the two lowest reference barriers for 1,139 eligible reactant groups; the inset shows the number of pathways per group. \textbf{(d)} Pairwise ranking accuracy versus absolute reference gap across all 72,509 non-tied within-reactant pairs (pooled reactant-grouped fivefold OOF predictions for PARC and Uni-Mol2; full-dataset predictions for pretrained UMA and lower-level baselines). Bins are left-closed and right-open, with the last bin including gaps of at least 20 kcal~mol$^{-1}$. Error bars denote nominal 95\% pair-level Wilson intervals; the dashed line marks random ordering.}
\label{fig:1}
\end{figure}

For pathways sharing a reactant, the common reactant energy cancels from the difference between their electronic barriers, so their ordering depends only on relative transition-state energies. Grouping the 11,916 complete gas-phase reactions of rRDB7 (CCSD(T)-F12a/cc-pVDZ-F12 reference energies; Section~\ref{sec:m-data}) by reactant geometry yields 1,155 reactant groups, of which 1,139 enter the top-1 evaluation (Figure~\ref{fig:1}a). For the C$_5$H$_3$NO reactant in Figure~\ref{fig:1}b, the two lowest CCSD(T)-F12a barriers are 42.8 and 47.0~kcal~mol$^{-1}$, yet GFN2-xTB and AIQM1 both assign the lower barrier to the second pathway. Such close competition is common: the median gap between the two lowest reference barriers is 7.0~kcal~mol$^{-1}$, and about 40\% of reactants have a gap below 5~kcal~mol$^{-1}$ (Figure~\ref{fig:1}c). The failure of existing low-cost methods is correspondingly general. Across the 1,139 reactant groups, GFN2-xTB, AIQM1, ODM2, and ANI-1ccx identify the lowest-barrier channel for at most two-thirds of reactants, and their pairwise accuracy for pathways separated by $2\leq g<5$~kcal~mol$^{-1}$ (where $g=|E^{\ddagger}_{\mathrm{ref},1}-E^{\ddagger}_{\mathrm{ref},2}|$) sits near the 50\% random baseline (Figure~\ref{fig:1}d), reflecting large barrier errors in every reliability tier (Figure~S1).

To test whether coupled-cluster fine-tuning overcomes this failure for unseen chemistry, our central ranking test uses pooled out-of-fold (OOF) predictions from reactant-grouped fivefold cross-validation, in which each reaction is predicted by a model that never saw its reactant during training or validation (Section~\ref{sec:m-data}). Across all 72,509 non-tied pathway pairs, PARC orders 98.3\% correctly, including more than 99.9\% of pairs separated by at least 5~kcal~mol$^{-1}$ (Table~\ref{tab:summary}). In the chemically decisive $2\leq g<5$~kcal~mol$^{-1}$ interval, where competing channels are close enough to challenge electronic-structure methods yet far enough apart to control selectivity, PARC correctly orders 97.3\% of pairs. On the exact same pairs, this improves on pretrained UMA by 10 percentage points and on Uni-Mol2 by more than 28 points (Figure~\ref{fig:1}d, Table~\ref{tab:summary}). Even for near-degenerate pairs with $g<2$~kcal~mol$^{-1}$, PARC still orders more than three-quarters correctly (Table~\ref{tab:summary}).

Similar ranking accuracy holds on the reaction-level test set of 1,192 reactions (Table~\ref{tab:summary}). Here, PARC misses only a single pair above 2~kcal~mol$^{-1}$ (outperforming pretrained UMA in the $2\leq g<5$~kcal~mol$^{-1}$ window) and identifies the lowest-barrier pathway among the test pathways for 98.4\% of eligible reactant groups (counts for other baselines are given in SI Table~S4). Because this test set contains only a subset of the pathways of each reactant, the grouped OOF evaluation above provides the more demanding benchmark of pathway ranking.

\begin{table}[!tbp]
\centering
\caption{PARC ranking and energy accuracy against CCSD(T)-F12a in two distinct evaluation sets. MAEs and reference gaps $g$ are in kcal~mol$^{-1}$. Pair entries give correctly ordered pairs/eligible pairs; reactions and pathway pairs have different denominators. Grouped fivefold OOF pools one held-out prediction per reaction from five separately trained models.}
\label{tab:summary}
\begin{tabular}{lrr}
\toprule
Quantity & Reaction-level test & Grouped fivefold OOF \\
\midrule
Evaluated reactions & 1,192 & 11,916 \\
Forward-barrier MAE & 0.594 & 0.717 \\
Backward-barrier MAE & 0.629 & 0.735 \\
Reaction-energy MAE & 0.211 & 0.264 \\
Pairwise, $g<2$ & 31/41 & 3,446/4,448 \\
Pairwise, $2\leq g<5$ & 63/64 & 6,058/6,224 \\
Pairwise, $g\geq5$ & 604/604 & 61,802/61,837 \\
\bottomrule
\end{tabular}
\end{table}

\FloatBarrier
\subsection{Barrier Accuracy and State-Resolved Errors}\label{sec:accuracy}

The barrier errors of the grouped evaluation are also low. Across all 11,916 reactions, pooled OOF MAEs are 0.72~kcal~mol$^{-1}$ for forward barriers, 0.73~kcal~mol$^{-1}$ for backward barriers, and 0.26~kcal~mol$^{-1}$ for reaction energies (Table~\ref{tab:summary}). Relative to pretrained UMA and Uni-Mol2 on the same reactions, PARC reduces the forward-barrier error by more than 2.6-fold and eightfold, respectively. Performance is consistent across all five folds (Figure~S2), and fold-specific metrics together with additional training comparisons are reported in the SI tables.

\begin{figure}[!tbp]
\centering
\includegraphics[width=\linewidth]{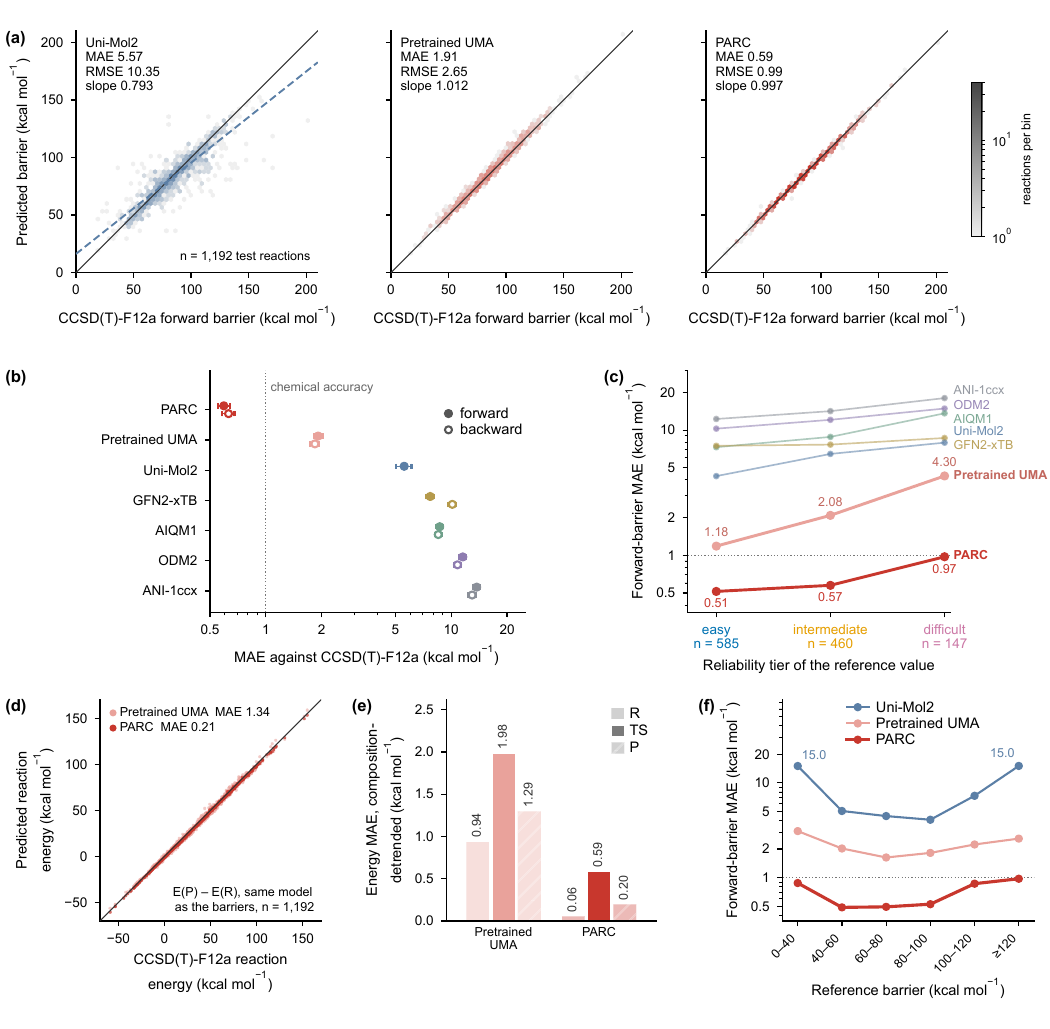}
\caption{Energy accuracy on the 1,192-reaction test set against CCSD(T)-F12a. \textbf{(a)} Predicted versus reference forward barriers. \textbf{(b)} Forward- and backward-barrier MAEs with 95\% reactant-cluster bootstrap intervals; Uni-Mol2 predicts forward barriers only. \textbf{(c)} Forward-barrier MAEs by electronic-structure diagnostic tier (585 easy, 460 intermediate, 147 difficult). \textbf{(d)} Reaction energies $E(\mathrm{P})-E(\mathrm{R})$ from the same total-energy predictions against CCSD(T)-F12a. \textbf{(e)} Composition-detrended residual MAEs for reactants, transition states, and summed products comparing pretrained UMA and PARC. \textbf{(f)} Forward-barrier MAEs across reference barrier-height ranges. Errors are in kcal~mol$^{-1}$.}
\label{fig:2}
\end{figure}

Consistent sub-kcal~mol$^{-1}$ accuracy is obtained on the 1,192 reaction-level test reactions, where PARC predictions follow the reference forward barriers closely across the full 0--200~kcal~mol$^{-1}$ range (Figure~\ref{fig:2}a). The forward-barrier MAE is 0.59~kcal~mol$^{-1}$ (95\% reactant-cluster bootstrap interval, 0.55--0.64~kcal~mol$^{-1}$) with a near-zero mean signed error ($-0.09$~kcal~mol$^{-1}$), placing 83.4\% of reactions within 1~kcal~mol$^{-1}$ and 95.8\% within 2~kcal~mol$^{-1}$ of the reference. Because barriers and reaction energies derive from one total-energy potential, PARC maintains comparable accuracy for backward barriers (Figure~\ref{fig:2}b, Table~\ref{tab:summary}) while lowering the reaction-energy MAE by more than sixfold relative to pretrained UMA, down to 0.21~kcal~mol$^{-1}$ (Figure~\ref{fig:2}d). Compared with pretrained UMA and Uni-Mol2 on this test set, PARC cuts the forward-barrier MAE by more than threefold and ninefold, respectively (Figure~\ref{fig:2}b). Remarkably, PARC retains sub-kcal~mol$^{-1}$ accuracy across all three electronic-structure diagnostic tiers, reducing the error of pretrained UMA by more than fourfold on the difficult tier (Figure~\ref{fig:2}c).

To understand how pure total-energy supervision achieves this improvement without force or barrier labels, we tracked validation barrier errors during fine-tuning (which decrease steadily to roughly 0.6~kcal~mol$^{-1}$ by epoch 100; Figure~S3) and decomposed test-set total-energy errors into composition-detrended residuals for reactants, transition states, and summed products (Figure~\ref{fig:2}e; Section~\ref{sec:m-stats}). As shown in Figure~\ref{fig:2}e, pretrained UMA exhibits roughly twice the residual error on transition states as on reactants, consistent with the stretched bonds and delocalized electron density of transition states. Fine-tuning with PARC removes nearly all reactant and product error and reduces the transition-state residual by more than threefold, demonstrating that improving barriers requires refining transition-state energetics rather than equilibrium thermochemistry alone (see SI for training ablations). With reactant and product errors largely removed, the transition state remains the primary source of residual barrier error (Figure~S4). Even so, PARC keeps forward-barrier MAEs below 1~kcal~mol$^{-1}$ across all reference barrier heights (Figure~\ref{fig:2}f) and molecular sizes in rRDB7 (Figure~S5).

\FloatBarrier
\subsection{Model Disagreement Identifies Difficult Electronic Structures}\label{sec:delta}
\begin{figure}[!tbp]
\centering
\includegraphics[width=\linewidth]{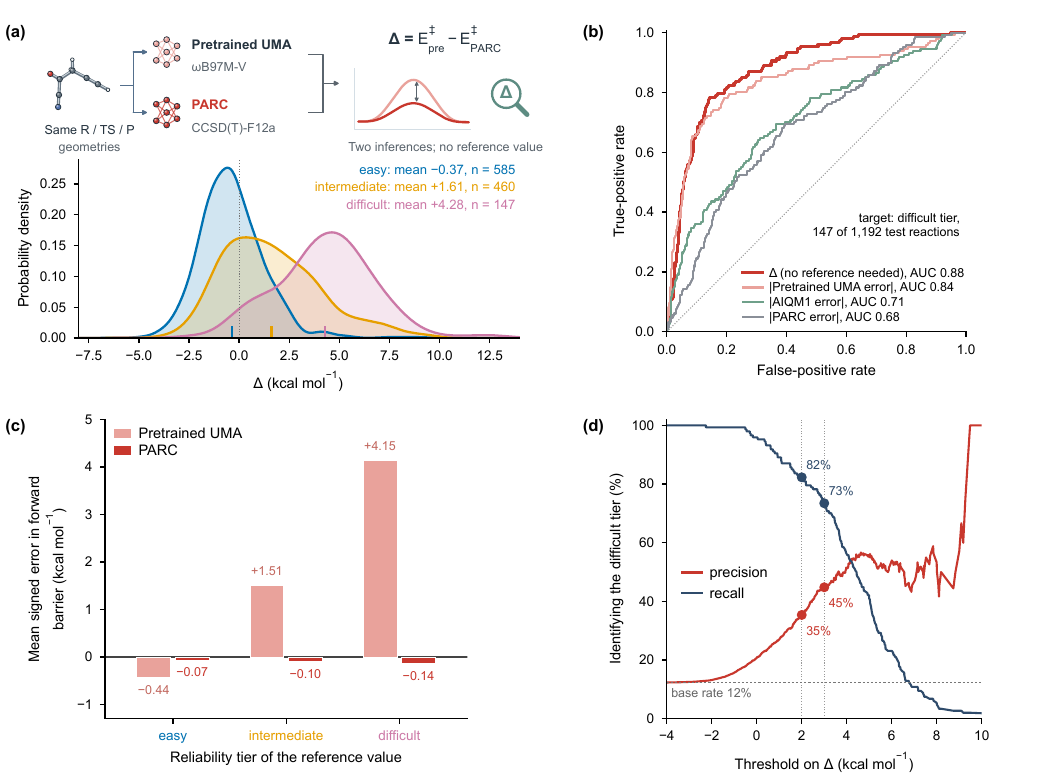}
\caption{Signed model disagreement as a screen for published difficult-tier labels on the 1,192-reaction test set. \textbf{(a)} Definition and distribution of $\Delta$, pretrained UMA minus PARC forward barriers, in kcal~mol$^{-1}$. \textbf{(b)} ROC curves against the difficult-tier labels, including absolute-error scores that require reference energies. \textbf{(c)} Mean signed forward-barrier errors by reference tier. \textbf{(d)} Precision and recall when reactions with signed $\Delta$ at or above the threshold are flagged.}
\label{fig:3}
\end{figure}

The sharp divergence between pretrained UMA and PARC on difficult transition states (Figure~\ref{fig:2}c) offers an immediate diagnostic benefit at no additional cost. We define the signed disagreement $\Delta=E^{\ddagger}_{\mathrm{pre}}-E^{\ddagger}_{\mathrm{PARC}}$ as the forward barrier predicted by pretrained UMA minus that predicted by PARC on the same supplied geometries (Figure~\ref{fig:3}a). Across the 1,192 reaction-level test reactions, mean $\Delta$ shifts progressively from slightly negative on the easy tier to over $+4$~kcal~mol$^{-1}$ on the difficult tier, cleanly separating the three rRDB7 diagnostic tiers without using any reference energy (Figure~\ref{fig:3}a).

Remarkably, when screening difficult-tier transition states against the other two tiers, this reference-free $\Delta$ score reaches a receiver operating characteristic area under the curve (ROC AUC) of 0.88, outperforming even reference-dependent absolute-error scores for pretrained UMA, AIQM1, and PARC (Figure~\ref{fig:3}b). Figure~\ref{fig:3}c explains the physical origin of this advantage. Pretrained UMA inherits the systematic behavior of $\omega$B97M-V and develops a large positive bias on difficult transition states where stretched bonds and static correlation intensify, whereas PARC stays nearly unbiased across all three tiers. The tier-wise mean $\Delta$ therefore equals the difference between the mean signed errors of the two models (SI Section S6), preserving directional electronic-structure signal that unsigned error magnitudes lose.

This separation translates directly into practical screening for large reaction networks (Figure~\ref{fig:3}d). Flagging reactions with $\Delta\geq2$~kcal~mol$^{-1}$ recovers more than 80\% of difficult transition states while selecting fewer than a third of the dataset, roughly tripling the 12\% base rate. Raising the threshold to 3~kcal~mol$^{-1}$ further lifts precision to more than 3.5-fold enrichment while still capturing nearly three-quarters of difficult cases (Figure~\ref{fig:3}d). Because $\Delta$ requires only two model evaluations on the input geometries and no reference energy, it offers an immediate screen for large reaction networks, flagging electronically difficult transition states so that multireference or other higher-level calculations can be directed to them.

\FloatBarrier
\subsection{Surpassing Modern DFT and Kinetic Implications}\label{sec:dft}

Because pretrained UMA is itself a machine-learned surrogate trained on $\omega$B97M-V data,\cite{r38,r39} a direct benchmark against quantum-chemical DFT is needed to confirm that PARC surpasses the underlying density functional itself. We therefore computed strictly paired unrestricted Kohn--Sham (UKS) $\omega$B97M-V/def2-TZVPD barriers for 1,171 test reactions (Section~\ref{sec:m-baselines}). Pretrained UMA closely reproduces this level of theory, matching direct UKS forward- and backward-barrier MAEs against CCSD(T)-F12a to within 0.02~kcal~mol$^{-1}$ (Figure~S6) and directly illustrating the DFT accuracy ceiling of pretrained foundation potentials.

Fine-tuning on CCSD(T)-F12a energies takes PARC well beyond this DFT accuracy. On the same 1,171 reactions, PARC lowers the forward- and backward-barrier MAEs relative to direct UKS by 1.29~kcal~mol$^{-1}$ (95\% reactant-cluster bootstrap interval, 1.19--1.40~kcal~mol$^{-1}$) and 1.19~kcal~mol$^{-1}$ (1.08--1.30~kcal~mol$^{-1}$), down to 0.59 and 0.63~kcal~mol$^{-1}$, respectively (Figure~\ref{fig:4}b, in-domain reference). This threefold error reduction persists even when difficult-tier references are excluded, and PARC achieves the lowest error in every reliability tier (Figure~S7). On this paired set, PARC also outperforms direct UKS in ranking pathways separated by $2\leq g<5$~kcal~mol$^{-1}$, missing only 1 of 63 pairs compared with 4 for $\omega$B97M-V.

Because activation barriers enter rate constants exponentially under transition-state theory, this threefold drop in barrier error has a direct kinetic payoff. An electronic-barrier error $\delta E^{\ddagger}$ shifts a rate constant by $\exp(|\delta E^{\ddagger}|/RT)$, whose geometric mean over a set of reactions is $\exp(\mathrm{MAE}/RT)$. At 298~K, reducing the forward-barrier MAE from the $\omega$B97M-V level to 0.59~kcal~mol$^{-1}$ lowers this rate-error factor nearly tenfold, from about 25 to 2.7 on the rRDB7 test set (Figure~S8a).

\FloatBarrier
\subsection{Transfer of Coupled-Cluster Accuracy to Large Reactions}\label{sec:transfer}

\begin{figure}[!tbp]
\centering
\includegraphics[width=\linewidth]{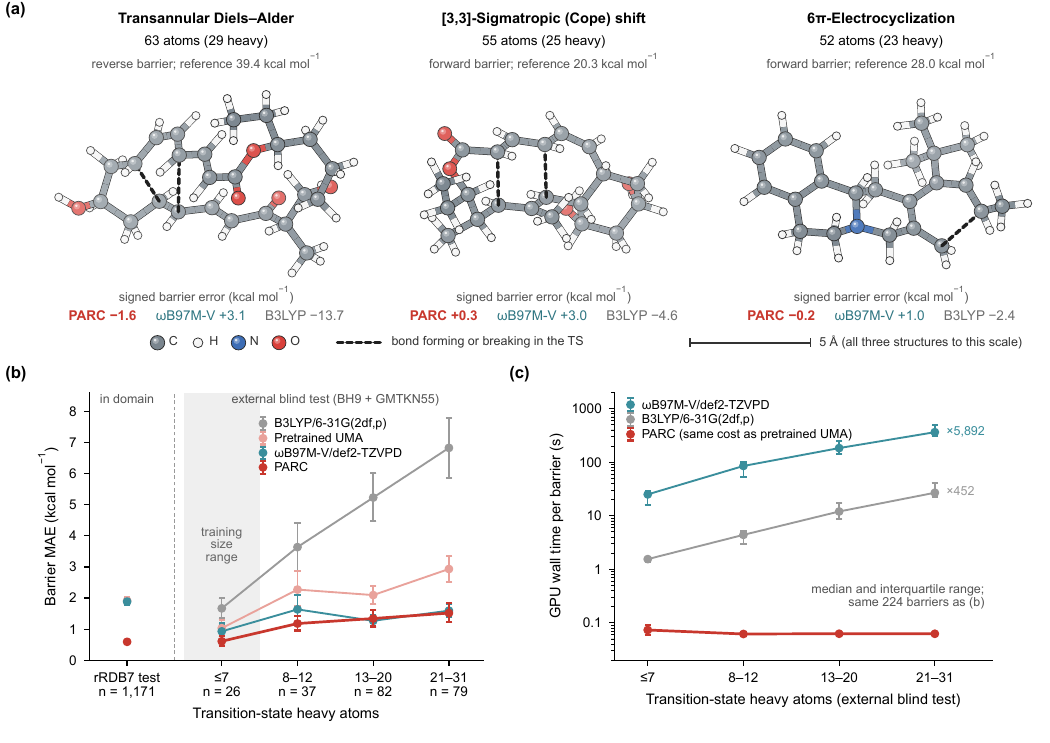}
\caption{Transfer of coupled-cluster accuracy to large, out-of-distribution reactions and computational scaling. \textbf{(a)} Representative large transition-state structures from the BH9 and GMTKN55 external blind test, with forming and breaking bonds dashed and the signed barrier errors of PARC, $\omega$B97M-V, and B3LYP annotated, illustrating generalization beyond PARC's small unimolecular training domain ($\leq7$ heavy atoms). \textbf{(b)} Barrier MAE as a function of transition-state heavy-atom count across all 224 external barriers, alongside the 1,171 rRDB7 test reactions from the paired DFT comparison as the in-domain reference (where pretrained UMA and $\omega$B97M-V overlap). The grey band denotes the training size range; error bars show 95\% bootstrap confidence intervals. \textbf{(c)} Single-GPU wall time per barrier across the four external size bins (median and interquartile range), highlighting 452-fold and 5,892-fold speedups over B3LYP and $\omega$B97M-V, respectively, for the largest transition states (pretrained UMA has the same inference cost as PARC).}
\label{fig:4}
\end{figure}

Coupled-cluster accuracy learned from small molecules matters only if it carries over to the larger reactions that chemists study. We therefore applied PARC blind to 224 external barriers from the BH9 and GMTKN55 benchmarks that share no reaction with rRDB7 (neutral closed-shell H, C, N, and O species; Section~\ref{sec:m-baselines}).\cite{r6,r61} Although PARC was trained exclusively on small unimolecular reactions with at most seven heavy atoms, these external transition states contain up to 63 atoms and 31 heavy atoms, and 88\% exceed the largest heavy-atom count in the training set (Figure~\ref{fig:4}a,b).

Across all 224 external barriers, PARC achieves the lowest error of all methods compared, with an MAE of 1.29~kcal~mol$^{-1}$ and essentially no systematic error (mean signed error $+0.02$ vs $+1.01$~kcal~mol$^{-1}$ for $\omega$B97M-V/def2-TZVPD). Overall, PARC improves on $\omega$B97M-V/def2-TZVPD by 0.11~kcal~mol$^{-1}$, lowers the error of pretrained UMA by 44\%, and cuts the error of B3LYP/6-31G(2df,p) nearly fourfold (Figure~\ref{fig:4}b). Crucially, fine-tuning lowers pretrained UMA's error by nearly half even for the largest 21--31 heavy-atom transition states (down to 1.52~kcal~mol$^{-1}$), holding PARC's error growth from the smallest to the largest bin below 1~kcal~mol$^{-1}$, less than half that of pretrained UMA and more than fivefold smaller than B3LYP. PARC stays below $\omega$B97M-V in three of the four size ranges and remains statistically comparable in the largest bin (Figure~\ref{fig:4}b). What PARC learns from coupled-cluster energies is therefore a transferable correction to the DFT-level energy surface rather than a description tied to its small-molecule training chemistry.

Equally important for routine use on large molecules, PARC delivers this accuracy at a tiny fraction of DFT cost (SI Section S12). On a single GPU, PARC evaluates each barrier in 0.06--0.07~s regardless of molecular size whereas DFT costs rise steeply, making PARC 452 times faster than B3LYP and 5,892 times faster than $\omega$B97M-V for the largest transition states (Figure~\ref{fig:4}c). For a glycine 32-mer with 227 atoms, a single B3LYP energy takes 88~min compared with 0.04~s for PARC, an acceleration exceeding five orders of magnitude (SI Section S13). To test whether these gains in gas-phase electronic energies carry over to kinetics in solution, we next combined PARC barriers with published thermal and solvent corrections and compared the predictions with experiment.

\FloatBarrier
\subsection{Comparison with Experimental Rates and Product Selectivity}\label{sec:experiment}

For this experimental test, we evaluated PARC on the solution-phase kinetic compilation of Chung and Green,\cite{r57} covering 65 temperature--solvent conditions across four bimolecular reactions: isoprene with maleic anhydride (R8), cyclopentadiene with methyl vinyl ketone (R9), cyclopentadiene with acrylonitrile (R10), and cyclohexene epoxidation by perbenzoic acid (R13). Because these bimolecular transition states contain 9--16 heavy atoms, they also test transfer beyond PARC's unimolecular training set. PARC supplies gas-phase electronic barriers on the published geometries, combined with the published B3LYP thermal and COSMO-RS corrections, while the four DFT functionals retain their published geometries, basis sets, and corrections (SI Section S14).

\begin{figure}[!tbp]
\centering
\includegraphics[width=\linewidth]{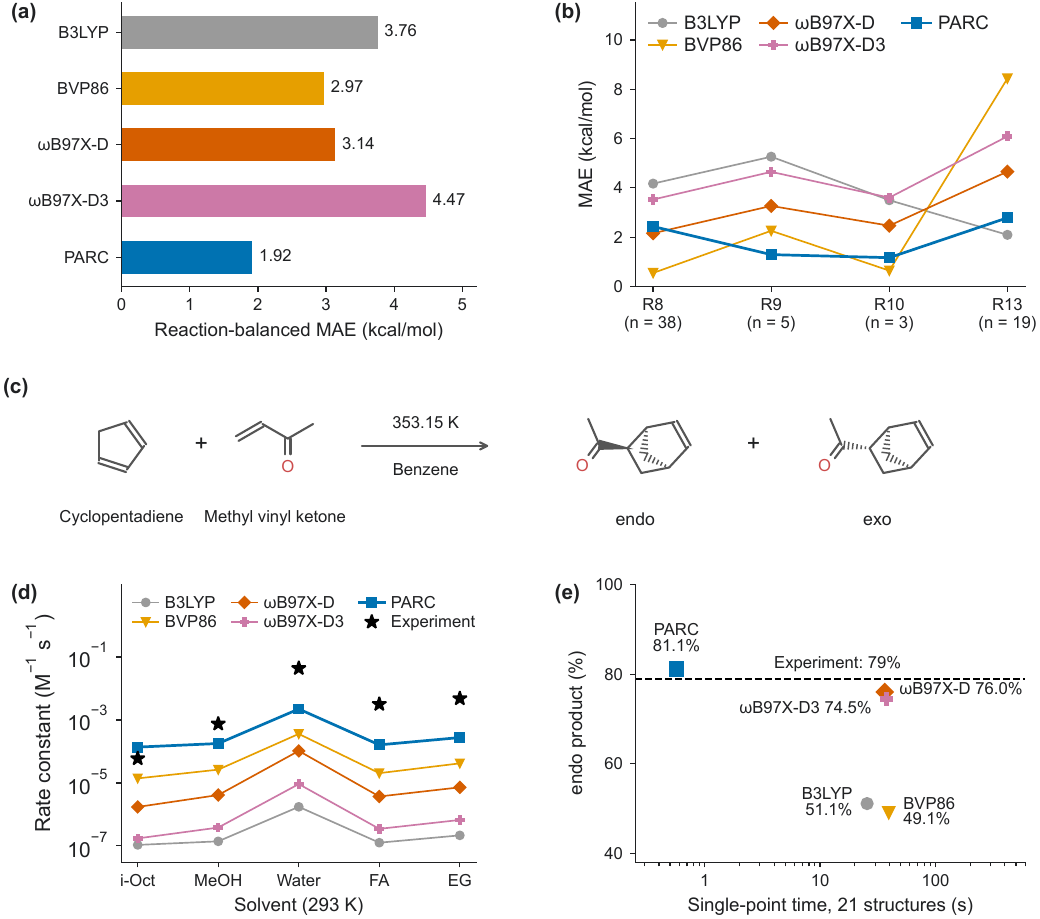}
\caption{Experimental kinetics, selectivity, and single-point cost. \textbf{(a,b)} Reaction-balanced and per-reaction effective-activation-free-energy MAEs for four reactions and 65 conditions.\cite{r57} The four DFT functionals retain their published settings (SI Section S14.2). Counts are conditions. \textbf{(c)} Cyclopentadiene--methyl vinyl ketone selectivity experiment in benzene at 353.15~K. \textbf{(d)} Experimental absolute rates at 293~K (stars) and predictions in five solvents. i-Oct, isooctane; MeOH, methanol; FA, formamide; EG, ethylene glycol. PARC retains the B3LYP thermal and COSMO-RS corrections. \textbf{(e)} \textit{Endo} fractions at 353.15~K versus local GPU single-point times for 21 R/TS records, including repeated reactants. The dashed line is the experimental 79\% in benzene.\cite{r58} Predictions use published gas-phase thermal factors without differential solvation. Timing details are given in SI Section S14.4.}
\label{fig:5}
\end{figure}

Expressing all bimolecular rates as effective activation free energies at a 1~M standard state and weighting the four reactions equally gives a reaction-balanced MAE of 1.92~kcal~mol$^{-1}$ for PARC, outperforming all four density functionals by 1.05 to 2.55~kcal~mol$^{-1}$ (Figure~\ref{fig:5}a,b; SI Section S14.2). Replacing the B3LYP electronic barriers with PARC values lowers the error across all three Diels--Alder reactions, correcting the systematic barrier overestimation typical of B3LYP for cycloadditions.

Among these cycloadditions, the reaction of cyclopentadiene with methyl vinyl ketone (R9) tests both absolute rates at 293~K in five solvents and \textit{endo}/\textit{exo} selectivity at 353.15~K in benzene (Figure~\ref{fig:5}c).\cite{r57,r58} Relative to B3LYP, PARC reduces the absolute logarithmic rate discrepancy in every solvent (Figure~\ref{fig:5}d). In isooctane, for example, B3LYP underestimates the experimental rate ($5.94\times10^{-5}$~M$^{-1}$~s$^{-1}$) by more than 550-fold, whereas PARC brings the prediction within 2.3-fold of experiment ($1.37\times10^{-4}$~M$^{-1}$~s$^{-1}$). The improvement in stereoselectivity is equally striking (Figure~\ref{fig:5}e). With the published gas-phase thermal factors and the same solvent correction for both pathways, B3LYP and BVP86 predict nearly equal mixtures at 353.15~K, missing the experimental 79\% \textit{endo} preference in benzene.\cite{r58} Replacing only the electronic barriers with PARC stabilizes the compact \textit{endo} transition state by 0.993~kcal~mol$^{-1}$ relative to the \textit{exo} pathway and raises the predicted \textit{endo} fraction from 51.1\% (B3LYP) to 81.1\%, bringing the prediction into close agreement with experiment without any fitting to experimental data (Figure~\ref{fig:5}e; a complementary fixed-geometry SMD assessment of differential solvation in benzene is given in SI Section S14.3).

Crucially, PARC delivers this accuracy at a small fraction of the cost of DFT (Figure~\ref{fig:5}e; SI Section S14.4). Evaluating the 21 reactant and transition-state structures of these reactions takes 0.57~s with PARC on a single GPU, 45 times faster than GPU-accelerated B3LYP and 64 to 69 times faster than the other three functionals.

\FloatBarrier
\section{Conclusions}\label{sec:conclusions}

We have demonstrated that fine-tuning a DFT-pretrained universal interatomic potential solely on CCSD(T)-F12a total energies breaks the density-functional accuracy ceiling, yielding a fast, thermodynamically consistent model, PARC, that predicts reaction energetics and competing-pathway selectivity at coupled-cluster accuracy. Across rRDB7, PARC delivers sub-kcal~mol$^{-1}$ barrier MAEs (0.59--0.73~kcal~mol$^{-1}$) and reaction-energy MAEs of 0.21--0.26~kcal~mol$^{-1}$, while raising unseen-reactant pathway ranking in the 2--5~kcal~mol$^{-1}$ window by 10 percentage points over pretrained UMA to 97\%. Crucially, pairing PARC with its DFT-pretrained parent model provides a zero-cost, reference-free diagnostic ($\Delta$, ROC AUC = 0.88) that outperforms reference-dependent error magnitudes in flagging electronically difficult transition states from their geometries alone.

Most importantly for practical chemistry, the coupled-cluster correction learned by PARC transfers robustly across both molecular scale and chemical environment. Trained exclusively on small unimolecular reactions with at most seven heavy atoms, PARC generalizes to 224 external barriers with transition states of up to 63 atoms, surpassing $\omega$B97M-V/def2-TZVPD in accuracy (MAE 1.29 vs 1.40~kcal~mol$^{-1}$) while running up to 5,900 times faster. Combined with published thermal and solvent corrections, PARC reproduces experimental solution-phase activation free energies far more closely than four widely used density functionals (MAE 1.92~kcal~mol$^{-1}$, improving by 1.05 to 2.55~kcal~mol$^{-1}$) and predicts a Diels--Alder \textit{endo} fraction of 81.1\% (experiment: 79\%; B3LYP: 51.1\%) at 45-fold lower cost than GPU-accelerated B3LYP.

Together, these results show that coupled-cluster-level reaction energetics no longer require running coupled-cluster calculations on the target molecules of interest. Extending total-energy fine-tuning to include forces and Hessians, alongside broader elemental and spin-state coverage, offers a direct path toward automated transition-state searches, kinetic modeling, and reaction-network exploration at coupled-cluster accuracy.

\section{Methods}\label{sec:methods}

\subsection{Electronic Structure Dataset and Splitting}\label{sec:m-data}
Reference reaction geometries and energies were drawn from rRDB7, the electronic-structure reassessment of the 11,926 gas-phase H/C/N/O reactions in RDB7 (up to seven heavy atoms per reactant, derived from GDB-7).\cite{r9,r10,r11} Reactant, transition-state, and product geometries were taken from the published RDB7 set ($\omega$B97X-D3/def2-TZVP).\cite{r10,r46} To establish a uniform, purely electronic \textit{ab initio} target across the dataset, electronic total energies were taken from the RHF-reference CCSD(T)-F12a/cc-pVDZ-F12 entries (``Full RDB7 without refinement'' worksheet of Liu et al.).\cite{r8,r11} Electronic-structure diagnostic classifications (easy, intermediate, and difficult) were retained separately for forward and backward barriers.\cite{r11} Excluding 10 reactions lacking complete structure labels left 11,916 complete reactions and 39,511 individual structures (11,916 reactants, 11,916 transition states, and 15,679 product fragments; excluded identifiers and provenance are documented in the SI). Forward barriers, backward barriers, and reaction energies are defined as $E(\mathrm{TS})-E(\mathrm{R})$, $E(\mathrm{TS})-E(\mathrm{P})$, and $E(\mathrm{P})-E(\mathrm{R})$, respectively, where $E(\mathrm{P})$ is the sum over product fragments.

For reaction-level evaluation, the 11,916 complete reactions were partitioned into 9,534 training, 1,190 validation, and 1,192 test reactions, keeping all structures of a given reaction in the same split. To evaluate generalization to completely unseen reactants and full competing-pathway manifolds, we additionally performed reactant-grouped fivefold cross-validation. Grouping reactant XYZ geometries across all 11,926 records prior to filtering yielded 1,155 reactant geometry groups (hashing and fold construction are described in the SI). In each fold, entire test reactant groups were held out from both training and validation so that all competing pathways of a given reactant were predicted by the same fold-specific model. Pooling held-out predictions across all five folds generated one unique out-of-fold (OOF) prediction per reaction across all 11,916 reactions, from which overall OOF metrics were computed directly.

\subsection{Model Architecture and Fine-Tuning}\label{sec:m-model}
PARC was initialized from the pretrained UMA-S-1p1 checkpoint using the molecular (\texttt{omol}) task in FairChem.\cite{r38,r39} Reactants, transition states, and individual product fragments were treated as separate structures and supervised solely on total electronic energies without force labels or explicit barrier or ranking losses. Elemental reference energies (H, C, N, O) were fitted via linear least squares strictly on each run's training split and held fixed thereafter; energy normalization used a zero mean and run-specific scale (detailed in the SI). Optimization employed AdamW (initial learning rate $10^{-4}$, weight decay $10^{-3}$, batch size 16) with FairChem's \texttt{PerAtomMAELoss} inside \texttt{DDPMTLoss} (coefficient 20). An initial 10-epoch cosine schedule was extended to 100 total epochs at the $10^{-6}$ learning-rate floor while retaining optimizer and scheduler states. Each run (reaction-level and five folds) started independently from the same pretrained checkpoint and was trained on NVIDIA RTX~PRO~6000D GPUs. Final inference checkpoints were selected using exponential-moving-average weights minimizing the mean validation forward- and backward-barrier MAE (epoch 100 for the reaction-level model and folds 2--5; epoch 99 for fold 1). Full training configurations, software environment, and validation learning curves for all six runs are provided in the SI.

\subsection{Baselines, External Benchmarks, and Experimental Comparisons}\label{sec:m-baselines}
The 84-million-parameter Uni-Mol2 model was initialized from official pretrained weights and fine-tuned to predict forward barriers directly from transition-state geometries using the exact same reaction-level and fivefold splits for 100 epochs (reaction-level checkpoint at epoch 97, validation MAE 5.58~kcal~mol$^{-1}$; fold-specific checkpoints in the SI).\cite{r54} Predictions for GFN2-xTB, ODM2, AIQM1, and ANI-1ccx were taken from published calculations and evaluated against the common CCSD(T)-F12a reference.\cite{r34,r48,r49,r50,r51,r52} Pretrained UMA-S-1p1 was evaluated on the same neutral singlet geometries (SI).\cite{r38,r39}

For paired DFT comparisons on rRDB7, unrestricted Kohn--Sham (UKS) $\omega$B97M-V/def2-TZVPD single-point energies (\texttt{def2/J}, \texttt{RIJCOSX}, \texttt{TightSCF}, \texttt{DEFGRID3}) were computed with ORCA 6.1.1,\cite{r47,r53} yielding 1,171 strictly paired reactions from the 1,192-reaction test set (distinct from the Q-Chem/def2-TZVP calculations in ref~\citenum{r11}). External transfer benchmarks were compiled from BH9 and GMTKN55 using their published geometries and reference barriers restricted to neutral closed-shell H/C/N/O species absent from rRDB7, yielding 224 external barriers.\cite{r6,r61} Single-point $\omega$B97M-V/def2-TZVPD and B3LYP/6-31G(2df,p) energies on this external set were computed using GPU4PySCF,\cite{r63} and all PARC and DFT timings were measured on a single NVIDIA RTX~PRO~6000D GPU per calculation (SI Section S12).

Solution-phase rate comparisons used the experimental compilation and quantum-chemical corrections of Chung and Green,\cite{r57} with gas-phase electronic barriers supplied by the fixed reaction-level PARC checkpoint on published geometries. Bimolecular rates were converted to effective activation free energies at a 1~M standard state, averaging absolute errors within each reaction before weighting the four reactions equally. Each DFT functional retained its published geometries, basis sets, and corrections (SI Section S14). Stereoselectivity was evaluated against the independent experimental \textit{endo}/\textit{exo} product ratio,\cite{r58} with fixed-geometry SMD benzene calculations\cite{r59} provided in SI Section S14.3.

\subsection{Pathway-Ranking Metrics and Statistical Analysis}\label{sec:m-stats}
Pathway ranking compares forward electronic barriers within each reactant geometry group over identical reaction sets and within-group pairs across all compared methods. Top-1 accuracy measures the fraction of eligible reactant groups ($\geq2$ pathways, excluding tied reference minima) for which the predicted lowest-barrier channel matches the reference minimum. Pairwise accuracy measures the fraction of within-reactant pathway pairs ordered identically to the reference, binned by reference gap $g=|E^{\ddagger}_{\mathrm{ref},1}-E^{\ddagger}_{\mathrm{ref},2}|$ ($g<2$, $2\leq g<5$, and $g\geq5$~kcal~mol$^{-1}$). Pairs with reference gaps $\leq10^{-8}$~kcal~mol$^{-1}$ were excluded as ties (leaving 72,509 of 72,512 pairs across the full dataset and 709 pairs in the reaction-level test set), while predicted gaps at or below this tolerance were scored as incorrect.

Signed errors are defined as prediction minus reference, with equal weight per reaction for MAE, RMSE, and mean signed error (all in kcal~mol$^{-1}$). Uncertainty intervals for barrier MAEs and paired MAE differences were computed from 10,000 reactant-cluster bootstrap resamples using identical resamples for paired comparisons; pairwise ranking accuracies report nominal 95\% pair-level Wilson intervals (further statistical details and the formal definition of $\Delta$ are given in the SI). To deconvolve state-specific errors across reactants, transition states, and summed product fragments on the 1,192 test reactions, total-energy errors for each state were separately detrended by no-intercept linear regression against C, H, N, and O atom counts.

\section*{Author Contributions}
X.W. developed PARC by fine-tuning UMA, fine-tuned Uni-Mol2, and curated the benchmark data. X.L. prepared the reaction geometries, assigned the reliability tiers, reoptimized and validated the transition states of the difficult tier, and performed the CCSD(T)-F12 reference calculations and the supplementary electronic-structure and DFT-gradient calculations, under the supervision of M.H.-G. L.C. evaluated the semiempirical and general-purpose machine-learning baselines. Z.S. designed the pathway-ranking benchmark, carried out the error analysis, compared the predictions with experimental rates and product selectivity, prepared the figures, and wrote the manuscript. X.W., L.C., and M.H.-G. revised the manuscript. All authors discussed the results and commented on the manuscript.

\section*{Notes}
The authors declare no competing financial interest.

\section*{Data and Code Availability}
The rRDB7 benchmark data, model predictions, evaluation scripts, training configurations, cross-validation split manifests, and source data for all figures, including the experimental kinetics and selectivity comparisons and the external blind-test set with its geometries, reference barriers, and DFT and PARC energies and timings, are available at \url{https://github.com/AI4QC/PARC}. The original RDB7 data are described by Spiekermann et al.\cite{r10}

\begin{acknowledgement}
This work was supported by the Start-up Fund of the Hong Kong University of Science and Technology. We thank HKUST Fok Ying Tung Research Institute and National Supercomputing Center in Guangzhou Nansha Sub-center for computational resources for the validation calculations.
\end{acknowledgement}

\begin{suppinfo}
Data provenance, geometry grouping and fold construction, training and checkpoint selection, numerical element references and energy normalization, statistical definitions, validation learning curves, grouped evaluation, and supplementary figures and tables for pathway ranking, barrier errors, state-resolved residuals, and difficult-tier screening, together with the external blind test on larger reactions, single-point cost versus system size, experimental rate comparisons, product-selectivity calculations, and measured single-point timings.
\end{suppinfo}

\end{document}